\documentclass[12pt]{iopart}
\usepackage{graphicx}
\usepackage{float}

\usepackage{color}

\usepackage{iopams}  
\usepackage{cancel}
\expandafter\let\csname equation*\endcsname\relax
\expandafter\let\csname endequation*\endcsname\relax
\usepackage{amsmath}
\begin{document}

\title[Regge--Teitelboim Cosmology with Nambu--Goto Brane Tension]%
{Regge--Teitelboim Cosmology with Nambu--Goto Brane Tension:
Observational Constraints}

\author{José Blanco$^{2,3}$\footnote{\texttt{jose.blancova@postgrado.uv.cl}},
Cuauhtemoc Campuzano$^{1}$\footnote{\texttt{ccampuzano@uv.mx}},
Giovany Cruz$^{1}$\footnote{\texttt{giocruz@uv.mx}}}

\address{${}^{1}$Facultad de Física, Universidad Veracruzana, Paseo No. 112,
Desarrollo Habitacional Nuevo Xalapa, Xalapa-Enríquez, 91097, Veracruz, México }
\address{
${}^{2}$Facultad de Matem\'aticas, Universidad Veracruzana, Paseo No. 112,
Desarrollo Habitacional Nuevo Xalapa, Xalapa-Enríquez, 91097, Veracruz, México
}
\address{ ${}^{3}$Instituto de Física y Astronomía, Facultad de Ciencias, Universidad de Valparaíso, Av. Gran Bretaña 1111, Playa Ancha, Valparaíso, Chile}

\vspace{10pt}
\begin{indented}
\item[]November, 2026
\end{indented}

\begin{abstract}
The $\Lambda$CDM model successfully describes the expansion of
the Universe, but the physical interpretation of its cosmological
constant remains an open question. Here we study a
Regge--Teitelboim cosmology in which spacetime is described as a
brane and a Dirac--Nambu--Goto term allows the contribution of
$\Lambda$ to be interpreted as brane tension. The embedding
dynamics leads to a cubic equation for the expansion rate that
recovers $\Lambda$CDM when the additional integration constant
vanishes. We constrain the model using DESI DR2 BAO measurements
and Pantheon+ supernovae calibrated with SH0ES, and compare it
with $\Lambda$CDM and $w$CDM. The embedding parameter is
consistent with zero within its $68\%$ credible interval. For
the adopted data and priors, Bayesian evidence slightly favors
$\Lambda$CDM over the brane model, while favoring the brane model
over $w$CDM.
\end{abstract}

%
%
%
%
%

\section{Introduction}
\label{sec:introduction}

The $\Lambda$CDM model describes cosmic expansion in terms of
cold matter and a cosmological constant $\Lambda$, which drives
the late-time acceleration of the Universe. Its observational
success makes it a reference against which other possibilities
can be tested. A common comparison is $w$CDM, which retains the
standard description of matter but allows the component
responsible for acceleration to have a constant equation-of-state
parameter $w\neq-1$. Baryon acoustic oscillation and Type Ia
supernova measurements can be used to assess whether this
additional freedom improves the description of the expansion
\cite{DESI2025,Brout2022}.

Here we explore a possibility with a geometric origin.
Following Regge and Teitelboim, we identify our
four-dimensional spacetime with the worldvolume swept
out by a three-dimensional spatial brane in a
five-dimensional Minkowski spacetime
\cite{regge1977general}.
The induced geometry of this worldvolume determines
the spacetime metric, while the embedding dynamics
governs its cosmological evolution.

This idea has important precedents. Davidson showed that,
even for $\Lambda=0$, the embedding contribution can change
the relation between matter density and expansion, as well
as the predicted age and deceleration of the Universe
\cite{davidson1999lambda0}. In the matter-dominated case he
studied, the expansion nevertheless remained decelerated.
Subsequent work developed geodetic brane cosmology and
identified an integration constant associated with departures
from Einsteinian evolution
\cite{karasik2003geodetic,cordero2012modified}. More recent
studies have explored the cosmological effects of additional
geometric terms in geodetic and Lovelock-type brane models
\cite{RojasCruzNatividad2024,Arroyo2026}. This raises an
observational question: how much can the embedding modify
late-time expansion while remaining consistent with the data?

The model studied here includes a tension associated
with the brane. The idea is similar to that of a soap film:
its energy increases with the area of the surface
\cite{capovilla2002stresses}. For a relativistic brane, the
analogous term is proportional to the worldvolume and
appears in the Dirac--Nambu--Goto action
\cite{dirac1962extensible,capovilla2019simultaneous}. In our
model, this tension has the same effect on the cosmological
equations as a cosmological constant. The analogy therefore
provides a geometric interpretation of $\Lambda$, although
the background expansion alone cannot distinguish it from
other contributions with the same effect.

Hereafter, RT denotes the Regge--Teitelboim model with
the Dirac--Nambu--Goto brane-tension term considered
in this work.
For a homogeneous and spatially flat universe, the model
leads to a cubic equation for the expansion rate $H(z)$.
When the integration constant associated with the embedding
vanishes, the expansion history of $\Lambda$CDM is recovered
exactly. We can therefore constrain the size of the
additional embedding contribution and assess whether the
data favour it. To this end, we use DESI DR2 BAO measurements
and Pantheon+ supernovae with SH0ES calibration. We compare
the parameter constraints, deceleration histories, and
Bayesian evidences of the brane model, $\Lambda$CDM, and
 $w$CDM. This allows us to determine whether
the embedding dynamics provides an observational improvement
over the reference models.

\section{Geometrical framework}
\label{sec:geometry}

We consider a brane whose worldvolume is a four-dimensional manifold
$m$ embedded in five-dimensional Minkowski spacetime $M$. We use
Latin indices $A,B,\ldots=0,\ldots,4$ for quantities defined in the
ambient spacetime, and Greek indices
$\mu,\nu,\ldots=0,\ldots,3$ for quantities defined on the worldvolume.
The embedding is specified by $y^A=X^A(x^\mu)$, where $y^A$ are
Cartesian coordinates on $M$ and $x^\mu$ are coordinates on $m$.
The tangent vectors $X^A_\mu:=\partial_\mu X^A$ determine the induced
metric,
$g_{\mu\nu}=X_\mu\cdot X_\nu
=\eta_{AB}X^A_\mu X^B_\nu$, where $\eta_{AB}$ is the metric of the
ambient spacetime. Since $m$ has codimension one, we choose a unit
normal vector $n^A$ satisfying $n\cdot X_\mu=0$ and $n\cdot n=1$.
We then define the extrinsic curvature as
$K_{\mu\nu}=X_\mu\cdot\partial_\nu n$.

The induced metric and extrinsic curvature enter the
geometric invariants from which brane actions can be
constructed \cite{RojasCruz2025}. To study
their variations, we consider normal deformations of the embedding,
$\delta X^A=\Phi n^A$, where $\Phi$ is a scalar field on $m$.
Tangential deformations correspond to reparametrizations of the
worldvolume, so the independent geometric deformation is described
by $\Phi$. Following \cite{capovilla1995geometry}, and with the
convention adopted above for $K_{\mu\nu}$, we obtain
\begin{equation}
\delta g_{\mu\nu}=2\Phi K_{\mu\nu},
\qquad
\delta K_{\mu\nu}
=-\nabla_\mu\nabla_\nu\Phi
+\Phi K_{\mu\rho}K^\rho{}_\nu,
\end{equation}
where $\nabla_\mu$ is the covariant derivative compatible with the
induced metric.

\section{Regge--Teitelboim model with brane tension}
\label{sec:rt_tension}

In the Regge--Teitelboim formulation, the embedding functions
$X^A(x^\mu)$ are the dynamical variables, and the worldvolume
metric is determined by them \cite{regge1977general}. We consider
the action
\begin{equation}
S[X,\psi]=
\frac{1}{2\kappa}\int_m d^4x\,\sqrt{-g}\,R
-\lambda\int_m d^4x\,\sqrt{-g}
+S_{\mathrm m}[g,\psi],
\label{eq:rt_tension_action}
\end{equation}
where $\kappa=8\pi G$ and $\lambda$ is the brane tension. The term
proportional to the worldvolume is analogous to the corresponding
term in the Dirac--Nambu--Goto action for a relativistic brane
\cite{dirac1962extensible,capovilla2019simultaneous}. In this
setting, the cosmological constant appearing in the equations is
understood as the contribution of the brane tension, with
$\Lambda=\kappa\lambda$.

We vary the action under a normal deformation of the embedding,
$\delta X^A=\Phi n^A$. Using
$\delta g_{\mu\nu}=2\Phi K_{\mu\nu}$ and discarding boundary terms,
we obtain
\begin{equation}
\delta S=
-\frac{1}{\kappa}\int_m d^4x\,\sqrt{-g}\,
\left(G^{\mu\nu}+\Lambda g^{\mu\nu}
-\kappa T^{\mu\nu}\right)K_{\mu\nu}\,\Phi,
\label{eq:rt_tension_variation}
\end{equation}
where $T^{\mu\nu}$ is the matter energy-momentum tensor. Since
$\Phi$ is arbitrary, the equation of motion is
\begin{equation}
\left(G^{\mu\nu}+\Lambda g^{\mu\nu}
-\kappa T^{\mu\nu}\right)K_{\mu\nu}=0.
\label{eq:rt_tension_eom}
\end{equation}
This equation gives the dynamical condition on the embedding: the
contraction with the extrinsic curvature must vanish, without
requiring the tensor in parentheses to vanish component by
component.

\subsection{Spatially flat cosmology}
\label{sec:rt_cosmology}

We consider a homogeneous and isotropic worldvolume and set the
curvature of its spatial sections to $k=0$. The induced metric
then takes the form
\begin{equation}
ds^2=-dt^2+a^2(t)\delta_{ij}\,dx^i dx^j,
\label{eq:flrw_flat}
\end{equation}
where $a(t)$ is the scale factor. This geometry admits an
embedding in five-dimensional Minkowski spacetime. Letting
$r^2=\delta_{ij}x^i x^j$, one choice of embedding functions,
adapted to the signature
$\eta_{AB}=\operatorname{diag}(-1,1,1,1,1)$, is
\cite{sheykin2016friedmann}
\begin{equation}
\begin{aligned}
X^0(t,\mathbf{x})
&=\frac{1}{2}\left[
a(t)(1+r^2)+\int^t\frac{d\tau}{\dot a(\tau)}
\right],\\
X^i(t,\mathbf{x})
&=a(t)x^i,\\
X^4(t,\mathbf{x})
&=\frac{1}{2}\left[
a(t)(r^2-1)+\int^t\frac{d\tau}{\dot a(\tau)}
\right].
\end{aligned}
\label{eq:flrw_embedding}
\end{equation}
On an interval where $\dot a\neq0$, these functions reproduce
\eqref{eq:flrw_flat} through
$g_{\mu\nu}=\eta_{AB}\partial_\mu X^A\partial_\nu X^B$.

Defining $H=\dot a/a$, the independent components of the
extrinsic curvature are
\begin{equation}
K^0{}_0=\sigma\left(H+\frac{\dot H}{H}\right),
\qquad
K^i{}_j=\sigma H\,\delta^i{}_j,
\label{eq:flrw_extrinsic_curvature}
\end{equation}
where $\sigma=\pm1$ denotes the chosen orientation of the normal
vector. We also assume a perfect fluid with energy density $\rho$
and pressure $p$, satisfying
$\dot\rho+3H(\rho+p)=0$. Substituting
\eqref{eq:flrw_extrinsic_curvature} into the equation of motion
\eqref{eq:rt_tension_eom}, we obtain
\begin{equation}
\frac{d}{dt}
\left[
a^4H\left(3H^2-\Lambda-\kappa\rho\right)
\right]=0.
\label{eq:rt_cosmology_conservation}
\end{equation}
The corresponding first integral is
\begin{equation}
a^4H\left(3H^2-\Lambda-\kappa\rho\right)=C,
\label{eq:rt_cosmology_first_integral}
\end{equation}
where $C$ is an integration constant associated with the
embedding. This structure of the cosmological equation also
appears in geodetic brane cosmology; in particular, it is
recovered from the more general model of
\cite{cordero2012modified} when its term linear in the extrinsic
curvature is set to zero. For $C=0$, the expanding branch $H>0$
satisfies the usual Friedmann equation.

We set $a_0=1$ and include nonrelativistic matter and radiation,
with $\rho=\rho_{m,0}a^{-3}+\rho_{r,0}a^{-4}$. We introduce
$E(z)=H(z)/H_0$ and the parameters
\begin{equation}
\Omega_{m,0}=\frac{\kappa\rho_{m,0}}{3H_0^2},
\qquad
\Omega_{r,0}=\frac{\kappa\rho_{r,0}}{3H_0^2},
\qquad
\Omega_{\lambda,0}=\frac{\Lambda}{3H_0^2},
\qquad
\Omega_{dr,0}=\frac{C}{3H_0^3}.
\label{eq:rt_density_parameters}
\end{equation}
The parameter $\Omega_{\mathrm{dr},0}$ labels the
embedding integration constant and is distinct from
the radiation density parameter $\Omega_{\mathrm{r},0}$.
With this sign convention for $\Omega_{dr,0}$ and using
$a=(1+z)^{-1}$, Eq.~\eqref{eq:rt_cosmology_first_integral}
becomes
\begin{equation}
E^3-
\left[
\Omega_{\lambda,0}
+\Omega_{m,0}(1+z)^3
+\Omega_{r,0}(1+z)^4
\right]E
-\Omega_{dr,0}(1+z)^4=0.
\label{eq:rt_friedmann_cubic}
\end{equation}
This is a modified Friedmann equation that is cubic in $E$.
The normalization $E(0)=1$ fixes the parameter associated with
the brane tension:
\begin{equation}
\Omega_{\lambda,0}
=1-\Omega_{m,0}-\Omega_{r,0}-\Omega_{dr,0}.
\label{eq:rt_lambda_constraint}
\end{equation}
Neglecting radiation gives the equation used in our analysis:
\begin{equation}
E^3-
\left[
1-\Omega_{m,0}-\Omega_{dr,0}
+\Omega_{m,0}(1+z)^3
\right]E
-\Omega_{dr,0}(1+z)^4=0.
\label{eq:rt_friedmann_cubic_matter}
\end{equation}
The cosmological evolution is obtained by following the real
root that satisfies $E(0)=1$ and remains positive and continuous
over the redshift interval considered.
\section{Statistical analysis}
\label{sec:statistical_analysis}

We constrain the late-time RT background using DESI DR2
baryon acoustic oscillation measurements \cite{DESI2025}
and the joint Pantheon+ and SH0ES supernova likelihood
\cite{Scolnic2022,Brout2022,Riess2022}. We assume spatial
flatness and neglect radiation over the redshift range
of the analysis. Flat $\Lambda$CDM and $w$CDM serve as
reference models.

The joint likelihood is
\begin{equation}
    \mathcal{L}(D\mid\boldsymbol{\theta},\mathcal{M})
    =
    \mathcal{L}_{\mathrm{BAO}}\,
    \mathcal{L}_{\mathrm{SN+SH0ES}},
    \label{eq:joint_likelihood}
\end{equation}
with the covariance matrices supplied with the datasets.
The SH0ES calibration enters through the Cepheid-host
distances in the supernova likelihood. We sample the
absolute magnitude $M_B$ with a uniform prior and impose
no additional Gaussian constraint on either $M_B$ or $H_0$.

The sound horizon at the baryon drag epoch is sampled
independently of the late-time background, with
\begin{equation}
    r_d \sim
    \mathcal{N}\!\left(
        147.09\,\mathrm{Mpc},
        (0.26\,\mathrm{Mpc})^2
    \right).
    \label{eq:rd_prior}
\end{equation}
This Gaussian calibration is based on the Planck 2018
TT,TE,EE+lowE+lensing result under the base-$\Lambda$CDM
assumptions \cite{Planck2018}. It is applied consistently
to all three models. The analysis therefore incorporates
a model-dependent CMB calibration, rather than the full
CMB likelihood; it does not extrapolate the RT background
to the baryon drag epoch.

\subsection{Parameters and priors}
\label{subsec:priors}

The sampled parameter vectors are
\begin{align}
\boldsymbol{\theta}_{\Lambda\mathrm{CDM}}
    &= \{\Omega_{\mathrm{m},0},H_0,M_B,r_d\},\\
\boldsymbol{\theta}_{w\mathrm{CDM}}
    &= \{\Omega_{\mathrm{m},0},H_0,w_0,M_B,r_d\},\\
\boldsymbol{\theta}_{\mathrm{RT}}
    &= \{\Omega_{\mathrm{m},0},H_0,
         \Omega_{\mathrm{dr},0},M_B,r_d\}.
\end{align}
Here $w_0$ is the constant dark-energy equation-of-state
parameter in $w$CDM. The initial priors are independent
and normalized, with distributions listed in
Table~\ref{tab:priors}.

\begin{table}[tbp]
\centering
\begin{tabular}{lll}
\hline
Parameter & Prior & Models\\
\hline
$\Omega_{\mathrm{m},0}$
    & $\mathcal{U}(0.1,0.5)$ & All\\
$H_0\,[\mathrm{km\,s^{-1}\,Mpc^{-1}}]$
    & $\mathcal{U}(40,100)$ & All\\
$M_B\,[\mathrm{mag}]$
    & $\mathcal{U}(-20,-18)$ & All\\
$r_d\,[\mathrm{Mpc}]$
    & $\mathcal{N}(147.09,0.26^2)$ & All\\
$w_0$
    & $\mathcal{U}(-3,-0.3)$ & $w$CDM\\
$\Omega_{\mathrm{dr},0}$
    & $\mathcal{U}(-0.15,0.30)$ & RT\\
\hline
\end{tabular}
\caption{Initial parameter priors.
$\mathcal{U}(a,b)$ and $\mathcal{N}(\mu,\sigma^2)$ denote
normalized uniform and Gaussian distributions, respectively.
For RT, the joint prior is subsequently conditioned on
the admissible background region.}
\label{tab:priors}
\end{table}

For the RT cubic background, written as $E^3-AE-B=0$
with $E=H/H_0$, the coefficients are
\begin{align}
    A(z) &=
    \Omega_{\mathrm{m},0}(1+z)^3
    +1-\Omega_{\mathrm{m},0}-\Omega_{\mathrm{dr},0},
    \\
    B(z) &= \Omega_{\mathrm{dr},0}(1+z)^4.
\end{align}
The implementation selects the largest positive regular
root and requires $E(0)=1$. Its admissible domain satisfies
$A>0$, $u>-1$, and $3E^2-A>0$ throughout
$0\leq z\leq2.33$, where
$u=3\sqrt{3}\,B/(2A^{3/2})$.
These restrictions define the implemented late-time
background domain; they do not establish perturbative
stability.

Let $\mathcal{P}$ denote this domain and $\pi_0$ the
normalized product prior in Table~\ref{tab:priors}.
The RT prior used for model comparison is
\begin{equation}
    \pi_{\mathrm{RT}}(\boldsymbol{\theta})
    =
    \frac{
        \pi_0(\boldsymbol{\theta})
        \mathbf{1}_{\mathcal{P}}(\boldsymbol{\theta})
    }{f_{\mathrm{phys}}},
    \qquad
    f_{\mathrm{phys}}
    =
    \int_{\mathcal{P}}
    \pi_0(\boldsymbol{\theta})\,d\boldsymbol{\theta}.
    \label{eq:physical_prior}
\end{equation}
The admissibility conditions couple
$\Omega_{\mathrm{m},0}$ and $\Omega_{\mathrm{dr},0}$;
the independent priors of the remaining parameters
integrate to unity. Numerical integration gives
$f_{\mathrm{phys}}=0.91470524$.

\subsection{Sampling and marginalized posterior constraints}
\label{subsec:posterior_constraints}

We sample the posterior using Cobaya 3.6.2
\cite{Torrado2021,Torrado2019ASCL} and its Metropolis MCMC
sampler \cite{LewisBridle2002,Lewis2013}, with four
independent chains per model. Each chain has an adaptive pilot
of 5000 accepted states, followed by a production run
of 40000 accepted states with a fixed proposal covariance.
The pilot is excluded from the analysis. We discard
the first $30\%$ of each production chain in Metropolis
time, accounting for residence weights, and retain
these weights when computing posterior summaries.

Convergence is assessed using the rank-normalized
$\widehat{R}$ statistic and the bulk and tail effective
sample sizes for all sampled parameters and the
log-posterior. Our criteria are
$\widehat{R}<1.01$, $\mathrm{ESS}_{\mathrm{bulk}}\geq1000$,
and $\mathrm{ESS}_{\mathrm{tail}}\geq400$.
All three models satisfy these requirements: the largest
$\widehat{R}$ is $1.00112$, and the smallest bulk and tail
effective sample sizes are approximately
$1.19\times10^4$ and $1.83\times10^4$, respectively.

Marginalized densities are analysed with GetDist
\cite{Lewis2019}. Table~\ref{tab:posterior_constraints}
reports weighted posterior medians and central $68\%$
credible intervals, defined by the 16th and 84th
percentiles. These summaries use the retained weighted
chains, without the additional thinning employed for
evidence estimation.

\begin{table}[tbp]
\centering
\begin{tabular}{lccc}
\hline
Parameter & $\Lambda$CDM & $w$CDM & RT\\
\hline
$\Omega_{\mathrm{m},0}$
& $0.2917^{+0.0072}_{-0.0070}$
& $0.2888^{+0.0079}_{-0.0078}$
& $0.2624^{+0.0484}_{-0.0547}$\\
$H_0\,[\mathrm{km\,s^{-1}\,Mpc^{-1}}]$
& $69.59^{+0.43}_{-0.44}$
& $69.26^{+0.55}_{-0.55}$
& $69.41^{+0.52}_{-0.51}$\\
$M_B\,[\mathrm{mag}]$
& $-19.3748^{+0.0119}_{-0.0120}$
& $-19.3800^{+0.0130}_{-0.0130}$
& $-19.3784^{+0.0132}_{-0.0132}$\\
$r_d\,[\mathrm{Mpc}]$
& $146.94^{+0.26}_{-0.26}$
& $146.94^{+0.25}_{-0.26}$
& $146.94^{+0.26}_{-0.26}$\\
$w_0$
& $-1$ (fixed)
& $-0.9645^{+0.0368}_{-0.0382}$
& ---\\
$\Omega_{\mathrm{dr},0}$
& ---
& ---
& $0.0288^{+0.0528}_{-0.0467}$\\
\hline
\end{tabular}
\caption{Posterior medians and central $68\%$ credible
intervals from DESI DR2 BAO and Pantheon+ with SH0ES
calibration, including the $r_d$ prior in
Eq.~\eqref{eq:rd_prior}.
Dashes indicate parameters absent from the corresponding
model.}
\label{tab:posterior_constraints}
\end{table}

The marginalized $H_0$ intervals overlap across the
three models, while the posterior widths of $r_d$
remain close to the standard deviation of its external
calibration. RT allows a substantially broader range
of $\Omega_{\mathrm{m},0}$ than either reference model.

\begin{figure}[tbp]
    \centering
    \includegraphics[width=0.85\linewidth]
    {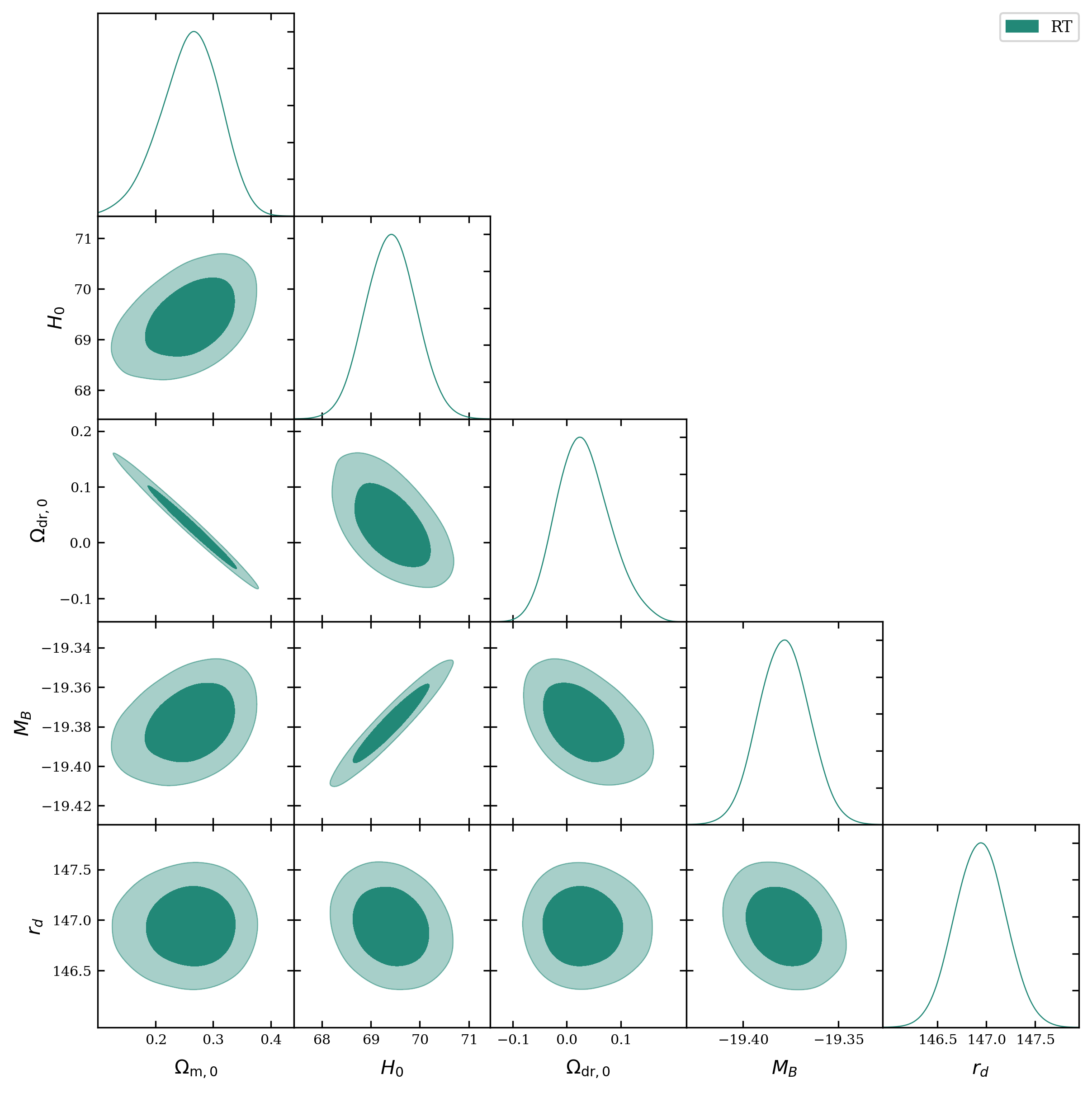}
    \caption{Marginalized posterior distributions of
    the RT parameters. Shaded contours enclose $68\%$
    and $95\%$ of the two-dimensional posterior
    probability; diagonal panels show the
    one-dimensional densities.}
    \label{fig:corner_rt}
\end{figure}

The central $95\%$ interval for the additional RT
parameter is
$-0.0584\leq\Omega_{\mathrm{dr},0}\leq0.1361$.
The $\Lambda$CDM limit,
$\Omega_{\mathrm{dr},0}=0$, lies within its central
$68\%$ interval, as does $w_0=-1$ in the $w$CDM analysis.
Neither extension therefore exhibits a significant
marginalized departure from its $\Lambda$CDM limit.
Figure~\ref{fig:corner_rt} displays the RT posterior
distributions.

\subsection{Deceleration parameter}
\label{subsec:deceleration}
\begin{figure}[tbp]
    \centering
    \includegraphics[width=0.65\linewidth]{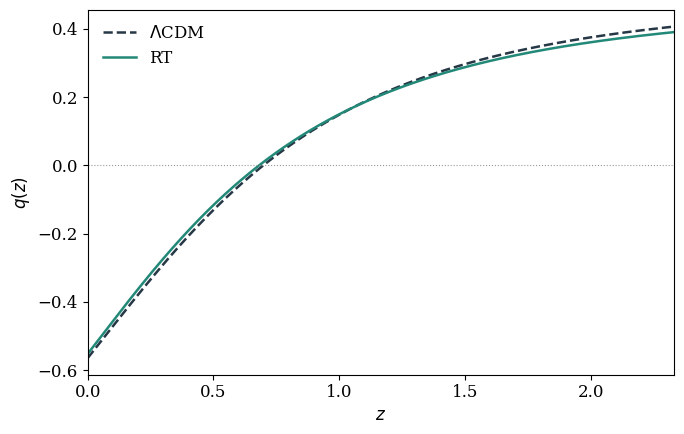}
    \caption{Deceleration parameter for RT (solid)
    and $\Lambda$CDM (dashed), evaluated at the minimum
    sampled $\chi^2_{\mathrm{BAO+SN}}$ points.
    The dotted line indicates $q=0$.}
    \label{fig:deceleration}
\end{figure}

We characterize the acceleration through the
deceleration parameter $q=-\ddot{a}/(aH^2)$,
with $q<0$ corresponding to accelerated expansion. Figure~\ref{fig:deceleration} compares the RT and
$\Lambda$CDM deceleration histories over
$0\leq z\leq2.33$. For each model, we select the
retained sample with the lowest
$\chi^2_{\mathrm{BAO+SN}}$. This criterion excludes
the Gaussian prior penalty on $r_d$ and does not
identify the maximum-posterior point. The selected
samples have not been refined by an independent
optimization.

The parameters determining these curves are
$\Omega_{\mathrm{m},0}=0.28997479$ for $\Lambda$CDM
and $(\Omega_{\mathrm{m},0},\Omega_{\mathrm{dr},0})
=(0.26476428,0.028301607)$ for RT.
They yield $q_0=-0.5650$ and $q_0=-0.5526$,
respectively. Interpolation of the curves gives
transition redshifts $z_{\mathrm{t}}\simeq0.6982$
for $\Lambda$CDM and $z_{\mathrm{t}}\simeq0.6814$
for RT.

At these selected points, RT has slightly weaker
present-day acceleration and a transition at lower
redshift. These differences describe the displayed
background histories; they are not marginalized
constraints on $q_0$ or $z_{\mathrm{t}}$.

\subsection{Bayesian evidence and model comparison}
\label{subsec:evidence}

The Bayesian evidence for model $\mathcal{M}$ is
\begin{equation}
    Z_{\mathcal{M}}
    =
    \int
    \mathcal{L}(D\mid\boldsymbol{\theta},\mathcal{M})
    \pi(\boldsymbol{\theta}\mid\mathcal{M})
    \,d\boldsymbol{\theta}.
    \label{eq:evidence}
\end{equation}
We estimate this integral from the posterior chains
with MCEvidence \cite{Heavens2017}. The estimator
receives the unnormalized posterior
$\mathcal{L}\pi_0$, including the normalization
constants of all uniform and Gaussian priors.
No additional division by a prior volume is applied.
All sampled parameters, including $M_B$ and $r_d$,
enter the nearest-neighbour calculation.

Residence weights are first used to reconstruct
Metropolis time, after which the chains are thinned
chronologically. The baseline strides are 34, 42,
and 60 for $\Lambda$CDM, $w$CDM, and RT, respectively,
giving pooled sample sizes of 9095, 7520, and 5323.
The baseline estimates use the first nearest neighbour,
$k=1$. Each chain retains at least 1000 samples, and
the maximum absolute lag-one correlation is below
$0.1$ for the sampled parameters and log-posterior.
As an additional boundary check, less than $1\%$ of
the weighted posterior mass lies within $1\%$ of the
width of either endpoint of each uniform-prior interval.

The original RT calculation assigns zero likelihood
to inadmissible backgrounds while retaining the
normalization of $\pi_0$. For the conditioned prior
in Eq.~\eqref{eq:physical_prior}, the evidence is
therefore
\begin{equation}
    \ln Z_{\mathrm{RT}}
    =
    \ln Z_{\mathrm{RT},0}
    -\ln f_{\mathrm{phys}}.
    \label{eq:rt_evidence_correction}
\end{equation}
The correction is $-\ln f_{\mathrm{phys}}=0.08915341$,
shifting the RT log-evidence from $-758.523337$
to $-758.434184$. This change in prior normalization
leaves the normalized posterior on the admissible
region unchanged.

\begin{table}[tbp]
\centering
\begin{tabular}{lrrr}
\hline
Model & $\ln Z$ & $\Delta\ln Z$ & $s_{\mathrm{chain}}$\\
\hline
$\Lambda$CDM & $-757.3173$ & $0.0000$  & $0.0138$\\
$w$CDM      & $-760.2361$ & $-2.9188$ & $0.0278$\\
RT          & $-758.4342$ & $-1.1169$ & $0.0303$\\
\hline
\end{tabular}
\caption{Log-evidence estimates and differences relative
to $\Lambda$CDM,
$\Delta\ln Z=\ln Z_{\mathcal{M}}-\ln Z_{\Lambda\mathrm{CDM}}$.
The RT value includes the correction in
Eq.~\eqref{eq:rt_evidence_correction}.
$s_{\mathrm{chain}}$ denotes the empirical standard
deviation across individual-chain estimates, not a
calibrated total uncertainty.}
\label{tab:evidences}
\end{table}

We assess estimator stability by increasing the
baseline thinning stride by factors of two and four
and varying the neighbour order over $k=1,\ldots,5$.
At $k=1$, the ranges of $\ln Z$ across thinning levels
are $0.0208$, $0.0169$, and $0.0304$ for $\Lambda$CDM,
$w$CDM, and RT, respectively. At the baseline thinning,
the corresponding ranges across neighbour orders are
$0.0057$, $0.0096$, and $0.0283$.
Both ranges and the individual-chain standard deviations
are below the adopted tolerance of $0.2$ for every model.
These checks establish stability under the tested
analysis choices, rather than a bound on all sources
of estimator bias.

We define the pairwise Bayes factor as
\begin{equation}
    B_{ij}=\frac{Z_i}{Z_j},
    \qquad
    \ln B_{ij}=\ln Z_i-\ln Z_j.
    \label{eq:bayes_factor}
\end{equation}
Thus, $B_{ij}>1$, or equivalently $\ln B_{ij}>0$,
favours the numerator model.
Table~\ref{tab:bayes_factors} summarizes the comparisons.

\begin{table}[tbp]
\centering
\begin{tabular}{llrrr}
\hline
Numerator & Denominator & $\ln B_{ij}$ & $B_{ij}$ & $s_{ij}$\\
\hline
$\Lambda$CDM & $w$CDM & $2.9188$  & $18.5183$ & $0.0310$\\
$\Lambda$CDM & RT     & $1.1169$  & $3.0552$  & $0.0332$\\
$w$CDM      & RT     & $-1.8019$ & $0.1650$  & $0.0411$\\
\hline
\end{tabular}
\caption{Pairwise Bayes factors.
The empirical scatter is
$s_{ij}=(s_{\mathrm{chain},i}^2+
s_{\mathrm{chain},j}^2)^{1/2}$; it is not a calibrated
total uncertainty on $\ln B_{ij}$.
All models satisfy the adopted sampling and
evidence-stability checks.}
\label{tab:bayes_factors}
\end{table}

For the adopted data and priors, the evidence ranks
$\Lambda$CDM above RT and $w$CDM.
The preference for $\Lambda$CDM over RT is modest,
with odds of approximately $3.06:1$ for equal prior
model probabilities. RT is preferred over $w$CDM by
approximately $6.06:1$. Conditioning the RT prior on
its admissible domain increases its evidence slightly
without changing this ordering.

These comparisons are conditional on the specified
parameter priors, the implemented RT background domain,
and the common $\Lambda$CDM-based calibration of $r_d$.
\section{Conclusions}
\label{sec:conclusions}

We have studied a spatially flat Regge--Teitelboim cosmology
with a Dirac--Nambu--Goto-type term. In this setting, the
contribution that plays the role of a cosmological constant
in the expansion equations can be interpreted as brane
tension. The embedding dynamics also introduces an
integration constant, leading to a cubic equation for the
expansion rate. When this constant vanishes, the model
recovers the $\Lambda$CDM expansion history. This provides
a geometric extension of the standard model whose
additional contribution can be tested observationally.

We constrain this contribution using DESI DR2 BAO
measurements and Pantheon+ supernovae calibrated with
SH0ES. The embedding parameter, $\Omega_{\mathrm{dr},0}$,
is consistent with zero within its $68\%$ credible
interval. The allowed solutions include expansion
histories close to $\Lambda$CDM and place bounds on
departures induced by the embedding. In RT, the matter
density has a broader credible interval than in the
reference models, while the $H_0$ intervals obtained
for the three models overlap.

For the adopted data, priors, and $r_d$ calibration,
Bayesian evidence favors $\Lambda$CDM over RT by a
factor of approximately $3.06$, and RT over $w$CDM
by a factor of about $6.06$. In this comparison, the
RT prior is normalized over the region where an
admissible cosmological solution exists. The results
show that the brane model is compatible with the
expansion data and quantify its additional contribution
relative to the alternatives considered.

In Regge--Teitelboim cosmology, the embedding functions
are the dynamical variables, and their deformations
induce perturbations of the geometry on the brane.
Covariant variational approaches to brane perturbations
provide a framework for studying such deformations
\cite{CapovillaCruzLopez2022}. This motivates
investigating whether solutions with similar expansion
histories can be distinguished through observables
such as structure growth or gravitational lensing. Such a perturbation analysis
lies beyond the scope of the present work and will
be pursued in future studies. The background
constraints obtained here provide an observational
basis for that investigation.

\section*{Acknowledgments}

GC acknowledges support from a postdoctoral fellowship under the
Estancias Posdoctorales por México 2023(1) program of SECIHTI
and thanks Efraín Rojas for fruitful discussions.
JB acknowledges financial support from SECIHTI through a doctoral
scholarship. CC and GC acknowledge partial support from the
Sistema Nacional de Investigadoras e Investigadores de México (SNII).
The authors gratefully acknowledge Raúl Montoya and the Complex
Systems and Artificial Intelligence Laboratory at the Universidad
Veracruzana for providing a stimulating environment for scientific
exchange and insightful discussions.

\section*{References}

\bibliography{apssamp}

@article{capovilla1995geometry,
  title={Geometry of deformations of relativistic membranes},
  author={Capovilla, Riccardo and Guven, Jemal},
  journal={Physical Review D},
  volume={51},
  number={12},
  pages={6736},
  year={1995},
  publisher={APS}
}

@inproceedings{regge1977general,
  author    = {Regge, Tullio and Teitelboim, Claudio},
  title     = {General Relativity {\`a} la String: A Progress Report},
  booktitle = {Proceedings of the First Marcel Grossmann Meeting},
  editor    = {Ruffini, Remo},
  pages     = {77},
  publisher = {North-Holland},
  year      = {1977}
}

@article{dirac1962extensible,
  author  = {Dirac, P. A. M.},
  title   = {An Extensible Model of the Electron},
  journal = {Proceedings of the Royal Society of London A},
  volume  = {268},
  pages   = {57--67},
  year    = {1962},
  doi     = {10.1098/rspa.1962.0124}
}

@article{capovilla2019simultaneous,
  author  = {Capovilla, Riccardo and Cruz, Giovany},
  title   = {A Covariant Simultaneous Action for Branes},
  journal = {Annals of Physics},
  volume  = {411},
  pages   = {167959},
  year    = {2019},
  doi     = {10.1016/j.aop.2019.167959}
}

@article{sheykin2016friedmann,
  author  = {Sheykin, A. A. and Paston, S. A.},
  title   = {Friedmann Cosmology in Regge--Teitelboim Gravity},
  journal = {International Journal of Modern Physics: Conference Series},
  volume  = {41},
  pages   = {1660128},
  year    = {2016},
  doi     = {10.1142/S2010194516601289},
  eprint  = {1511.09268},
  archivePrefix = {arXiv}
}

@article{cordero2012modified,
  author  = {Cordero, Rub{\'e}n and Cruz, Miguel and
             Molgado, Alberto and Rojas, Efra{\'i}n},
  title   = {Modified Geodetic Brane Cosmology},
  journal = {Classical and Quantum Gravity},
  volume  = {29},
  pages   = {175010},
  year    = {2012},
  doi     = {10.1088/0264-9381/29/17/175010},
  eprint  = {1109.2332},
  archivePrefix = {arXiv}
}

@article{Torrado2021,
  author  = {Torrado, Jesus and Lewis, Antony},
  title   = {{Cobaya}: Code for Bayesian Analysis of Hierarchical Physical Models},
  journal = {Journal of Cosmology and Astroparticle Physics},
  volume  = {2021},
  number  = {05},
  pages   = {057},
  year    = {2021},
  doi     = {10.1088/1475-7516/2021/05/057}
}

@article{Lewis2019,
  author  = {Lewis, Antony},
  title   = {{GetDist}: A Python Package for Analysing Monte Carlo Samples},
  journal = {Journal of Cosmology and Astroparticle Physics},
  volume  = {2025},
  number  = {08},
  pages   = {025},
  year    = {2025},
  doi     = {10.1088/1475-7516/2025/08/025}
}

@misc{Heavens2017,
  author        = {Heavens, Alan and Fantaye, Yabebal and
                   Mootoovaloo, Arrykrishna and Eggers, Hans and
                   Hosenie, Zafiirah and Kroon, Steve and
                   Sellentin, Elena},
  title         = {Marginal Likelihoods from {Monte Carlo Markov Chains}},
  year          = {2017},
  eprint        = {1704.03472},
  archivePrefix = {arXiv},
  primaryClass  = {stat.CO},
  url           = {https://arxiv.org/abs/1704.03472}
}

@misc{Torrado2019ASCL,
  author       = {Torrado, Jes{\'u}s and Lewis, Antony},
  title        = {{Cobaya}: Bayesian analysis in cosmology},
  year         = {2019},
  howpublished = {Astrophysics Source Code Library, record ascl:1910.019},
  url          = {https://ascl.net/1910.019}
}

@article{LewisBridle2002,
  author  = {Lewis, Antony and Bridle, Sarah},
  title   = {Cosmological parameters from {CMB} and other data:
             A {Monte Carlo} approach},
  journal = {Physical Review D},
  volume  = {66},
  pages   = {103511},
  year    = {2002},
  doi     = {10.1103/PhysRevD.66.103511}
}

@article{Lewis2013,
  author  = {Lewis, Antony},
  title   = {Efficient sampling of fast and slow cosmological parameters},
  journal = {Physical Review D},
  volume  = {87},
  pages   = {103529},
  year    = {2013},
  doi     = {10.1103/PhysRevD.87.103529}
}

@article{DESI2025,
  author  = {Abdul-Karim, M. and others},
  collaboration = {DESI},
  title   = {{DESI DR2} Results. {II}. Measurements of Baryon
             Acoustic Oscillations and Cosmological Constraints},
  journal = {Physical Review D},
  volume  = {112},
  number  = {8},
  pages   = {083515},
  year    = {2025},
  doi     = {10.1103/tr6y-kpc6}
}

@article{Scolnic2022,
  author  = {Scolnic, Dan and others},
  title   = {The {Pantheon+} Analysis: The Full Data Set
             and Light-curve Release},
  journal = {The Astrophysical Journal},
  volume  = {938},
  number  = {2},
  pages   = {113},
  year    = {2022},
  doi     = {10.3847/1538-4357/ac8b7a}
}

@article{Brout2022,
  author  = {Brout, Dillon and others},
  title   = {The {Pantheon+} Analysis: Cosmological Constraints},
  journal = {The Astrophysical Journal},
  volume  = {938},
  number  = {2},
  pages   = {110},
  year    = {2022},
  doi     = {10.3847/1538-4357/ac8e04}
}

@article{Riess2022,
  author  = {Riess, Adam G. and others},
  title   = {A Comprehensive Measurement of the Local Value
             of the Hubble Constant with
             1 km s$^{-1}$ Mpc$^{-1}$ Uncertainty
             from the Hubble Space Telescope and the {SH0ES} Team},
  journal = {The Astrophysical Journal Letters},
  volume  = {934},
  number  = {1},
  pages   = {L7},
  year    = {2022},
  doi     = {10.3847/2041-8213/ac5c5b}
}

@article{Planck2018,
  author  = {Aghanim, N. and others},
  collaboration = {Planck},
  title   = {{Planck 2018} Results. {VI}. Cosmological Parameters},
  journal = {Astronomy \& Astrophysics},
  volume  = {641},
  pages   = {A6},
  year    = {2020},
  doi     = {10.1051/0004-6361/201833910}
}

@article{davidson1999lambda0,
  author  = {Davidson, Aharon},
  title   = {$\Lambda=0$ Cosmology of a Brane-like Universe},
  journal = {Classical and Quantum Gravity},
  volume  = {16},
  pages   = {653--659},
  year    = {1999},
  doi     = {10.1088/0264-9381/16/3/003},
  eprint  = {gr-qc/9710005},
  archivePrefix = {arXiv}
}

@article{karasik2003geodetic,
  author  = {Karasik, David and Davidson, Aharon},
  title   = {Geodetic Brane Gravity},
  journal = {Physical Review D},
  volume  = {67},
  pages   = {064012},
  year    = {2003},
  doi     = {10.1103/PhysRevD.67.064012},
  eprint  = {gr-qc/0207061},
  archivePrefix = {arXiv}
}

@article{capovilla2002stresses,
  author  = {Capovilla, Riccardo and Guven, Jemal},
  title   = {Stresses in Lipid Membranes},
  journal = {Journal of Physics A: Mathematical and General},
  volume  = {35},
  pages   = {6233--6247},
  year    = {2002},
  doi     = {10.1088/0305-4470/35/30/302},
  eprint  = {cond-mat/0203148},
  archivePrefix = {arXiv}
}

@article{Arroyo2026,
  author  = {Arroyo, Amairani and Cordero, Rub{\'e}n
             and Cruz, Giovany and Rojas, Efra{\'i}n},
  title   = {Lovelock Type Brane Cosmology},
  journal = {Classical and Quantum Gravity},
  volume  = {43},
  pages   = {055008},
  year    = {2026},
  doi     = {10.1088/1361-6382/ae49dd},
  eprint  = {2509.05920},
  archivePrefix = {arXiv}
}

@article{CapovillaCruzLopez2022,
  author  = {Capovilla, Riccardo and Cruz, Giovany
             and L{\'o}pez, Edgar Yair},
  title   = {Covariant Higher Order Perturbations of Branes
             in Curved Spacetime},
  journal = {Physical Review D},
  volume  = {105},
  pages   = {025011},
  year    = {2022},
  doi     = {10.1103/PhysRevD.105.025011}
}

@article{RojasCruz2025,
  author  = {Rojas, Efra{\'i}n and Cruz, G.},
  title   = {Lovelock Type Brane Gravity from a Minimal
             Surface Perspective},
  journal = {Physics Letters B},
  volume  = {866},
  pages   = {139504},
  year    = {2025},
  doi     = {10.1016/j.physletb.2025.139504},
  eprint  = {2412.12399},
  archivePrefix = {arXiv}
}

@article{RojasCruzNatividad2024,
  author  = {Rojas, Efra{\'i}n and Cruz, G. and Natividad, J. C.},
  title   = {Dark energy as a geometrical effect in geodetic brane gravity},
  journal = {International Journal of Modern Physics A},
  volume  = {39},
  pages   = {2450069},
  year    = {2024},
  doi     = {10.1142/S0217751X24500696},
  eprint  = {2404.02867},
  archivePrefix = {arXiv}
}

\end{document}